\documentclass[conference]{IEEEtran}
\usepackage{cite}
\usepackage{amsmath,amssymb,amsfonts}
\usepackage{algorithmic}
\usepackage{graphicx}
\usepackage{textcomp}
\usepackage{xcolor}
\def\BibTeX{{\rm B\kern-.05em{\sc i\kern-.025em b}\kern-.08em
    T\kern-.1667em\lower.7ex\hbox{E}\kern-.125emX}}
\begin{document}

\title{Transmission Topology Optimization: \\Recent Advances and Future Perspectives}

\author{\IEEEauthorblockN{Zheyuan Liu, Tong Han*, Yanbo Chen, and Zhi Zhang}
\IEEEauthorblockA{\textit{School of Electrical and Electronic Engineering}, 
\textit{North China Electric Power University} \\
Beijing, China \\
than@ncepu.edu.cn}
}

\maketitle

\begin{abstract}
The large-scale integration of renewable energy and the continuous growth of electricity demand are placing increasing operational pressure on power systems. Meanwhile, new transmission corridors face difficult siting, long construction periods, and high investment costs. These challenges have encouraged many countries and regions to develop smarter and more flexible power grids. In this context, transmission networks should not be treated as fixed infrastructure. Topological actions, including line switching and substation reconfiguration, can regulate power flows, relieve congestion, and support renewable-energy integration. Transmission topology optimization (TTO) has therefore received increasing attention. This review synthesizes advances from the past five years in TTO models, solution methods, and application scenarios, and identifies key challenges and future directions. Overall, treating transmission topology as a controllable operational resource offers a promising path toward the safe, economical, and flexible operation of future transmission systems.
\end{abstract}


\section{Introduction}\label{sec-1}
In recent years, power systems have been undergoing a rapid transformation. The installed capacity of renewable sources, including wind and photovoltaic generation, continues to expand. New loads, such as electric vehicles, data centers, and electrified heating systems, are also growing steadily. Renewable-generation volatility and uncertainty increase the risks of congestion, voltage deviations, insufficient reserves, and reduced system stability. These risks impose stricter requirements on the secure, stable, and economical operation of power systems. Meanwhile, transmission lines and substations have long construction cycles, require substantial investment, and face siting and environmental constraints. Their expansion is also limited by land availability, environmental approval, and public acceptance. Consequently, new construction alone cannot resolve these issues in the short term. Existing transmission capacity and operational flexibility must therefore be used more effectively \cite{4-pesim-2}.

Existing research addresses these operational challenges by enhancing flexibility on both the generation and demand sides. Generation-side flexibility mainly arises from unit commitment, ramping capability, and reserve allocation, which help accommodate renewable-generation fluctuations. Demand response, electric vehicles, energy storage, data centers, and interruptible industrial loads can provide flexibility by shifting consumption or changing power output. However, these resources remain constrained by capacity, response speed, user behavior, and spatial distribution. Their availability may also vary by operating period and cannot always relieve a spatially localized transmission bottleneck. Reliance on either side alone is therefore unlikely to satisfy all flexibility requirements of future power systems. Accordingly, network-side regulation is also needed to improve power-flow distribution and coordinate generation, demand, and network resources \cite{4-pesim-1}.

Unlike generation- and demand-side flexibility, network-side flexibility directly modifies transmission paths and can address spatial mismatches between sources and loads. Changing the connection states of lines, busbars, and substation equipment can redistribute power flows without immediately constructing new transmission corridors. These actions can respond rapidly, support several operating modes, and improve the utilization of existing equipment. Network-side flexibility is therefore particularly useful when sufficient generation and demand flexibility exists but cannot reach a constrained area. Transmission topology optimization (TTO) is a principal means of exploiting this structural flexibility. TTO treats transmission-line switching, busbar splitting, and substation reconfiguration as optimization decisions coordinated with generation dispatch, reserve allocation, and security constraints. It thereby converts a nominally fixed network into a controllable resource and expands the feasible operating region by changing power-flow paths. This expanded region can improve congestion management, reduce operating costs, and increase the ability to accommodate renewable generation.

Although TTO can support economic dispatch, congestion management, and renewable-energy integration, practical deployment still faces limited model fidelity and high computational complexity. Incorporating dynamic-security and protection constraints also remains difficult. Candidate actions must be computed within operational time limits and remain feasible under AC power flow, equipment contingencies, and switching procedures. Recent research has consequently focused on more accurate models, scalable algorithms, substation reconfiguration, intelligent control, and operation under extreme weather. This review covers TTO studies published mainly from 2021 to 2026, organized around models, solution methods, and representative applications.

The remainder of this review is organized as follows. Section \ref{sec-2} reviews the principal TTO models. Section \ref{sec-3} discusses solution methods, and Section \ref{sec-4} presents representative applications. Section \ref{sec-5} examines challenges and future directions, followed by the summary in Section \ref{sec-6}.

\section{Modeling of TTO}\label{sec-2}
Recent research has extended topology optimization from transmission-line switching to busbar and substation equipment. The models can be broadly categorized as transmission-line switching, busbar splitting, and substation reconfiguration. Line switching alters line status, whereas busbar splitting changes connections among lines, generators, and loads. Substation reconfiguration also changes interconnections among busbars, coupling transformers, and circuit breakers. The three categories differ in control scope, decision variables, and security constraints. The following subsections outline their modeling approaches and key characteristics.

\subsection{Transmission Line Switching Model}
Under large disturbances, candidate switching actions must satisfy transient-stability constraints. Ref.~\cite{4-1757} integrates network switching into security-constrained optimal power flow (OPF) and transient-stability (TS) models. The formulation co-optimizes dispatch and switching while using robustness metrics to assess economic performance and transient-stability risk. 
This coordination is necessary because an economically attractive switching action may weaken transient performance after a severe disturbance. 
Network connectedness is another essential feasibility condition. Ref.~\cite{4-1355} formulates two post-contingency connectedness criteria as tractable constraints that can be embedded in security-constrained TTO models. 

For renewable integration, earlier work co-optimized alternating-current (AC) line switching and high-voltage direct-current (DC) flows under wind and generator uncertainty \cite{4-1127}. Ref.~\cite{4-1998} develops a multistage stochastic TTO model combining line switching and bus partitioning for AC and hybrid AC/DC grids. Its scenario-based structure represents how topology decisions evolve as renewable forecasts are updated. Ref.~\cite{4-b1-39} instead uses a two-stage distributionally robust chance-constrained model to reduce violations and renewable-energy curtailment. Ref.~\cite{4-1308} further separates corrective responses to renewable uncertainty and $N-k$ contingencies in a three-stage stochastic and distributionally robust model. 
Ref. \cite{4-2127} presents a two-level, three-stage formulation for robust AC OTS, addressing injection uncertainties in the day-ahead operation of power networks. 
Together, these studies show that TTO can improve stability, accommodate renewable variability, and reduce conventional-generation costs.

Moreover, recent TTO formulations have incorporated multiple objectives and explicitly represented topology transitions. Sequential multi-objective TTO coordinates worst-case $N-1$ line loading, maximum topological depth, number of topology changes, and time spent outside the reference topology \cite{4-2026-3}. Ref.~\cite{4-1309} instead co-optimizes the target topology and a feasible switching trajectory through intermediate states.

\subsection{Busbar Splitting Model}
Compared with disconnecting an entire line, busbar splitting regulates power flows more precisely by changing equipment connections across busbar sections. However, it also increases the number of possible topologies and the complexity of engineering-safety verification.

Busbar splitting reconfigures station-level connections without constructing new transmission lines, but substantially expands the discrete action space. Each rearrangement changes several electrical connections simultaneously, so line-based sensitivity factors cannot be applied directly. Ref.~\cite{4-1935} proposes bus-split distribution factors to rapidly estimate the resulting changes in DC power flows. Ref.~\cite{4-2003} uses a mixed-integer convex quadratic model to select topologies and validates their feasibility through nonlinear AC-OPF simulations. Its candidate-selection stage identifies the most promising station-level actions, reducing the burden of network-wide enumeration. This screening step is important because exhaustive evaluation becomes impractical when several substations can be reconfigured together.
\subsection{Substation Reconfiguration Model}
Substation reconfiguration must also address faults in couplers and busbars. Ref.~\cite{4-2026-1} proposes a security-constrained mixed-integer linear programming (MILP) model that considers $N-1$ contingencies of lines, couplers, and busbars. Its heuristic decomposition improves computational speed for large systems but does not guarantee global optimality. When multiple busbar splits are allowed, the method may miss beneficial combinations. Moreover, the initial AC power-flow linearization point can affect accuracy. Practical constraints such as multi-bus substations, protection coordination, and voltage stability also require further development.

\section{Solution Methods of TTO}\label{sec-3}
TTO couples discrete topology decisions with continuous dispatch and power-flow variables, producing large-scale mixed-integer problems. Network expansion, $N-1$ security constraints, and uncertainty further increase computational complexity. This section reviews conventional solution methods and artificial-intelligence-based solution methods for TTO. 

\subsection{Traditional Solution Methods}
\subsubsection{DC TTO Problem}
The core challenge lies in coupling binary switching variables with the power-flow equations. In DC TTO formulations, overly large big-$M$ constants weaken MILP relaxations and slow branch-and-bound search. Invalidly small constants, however, can exclude feasible operating points. Ref.~\cite{4-b1-30} derives tighter constants by solving a series of boundary problems. Facet-defining inequalities strengthen angle-difference bounds \cite{4-2026-2}, while graph-based iterations narrow the action space when all lines are switchable \cite{4-b1-32}. These approaches preserve the underlying DC model but improve its relaxation or reduce the candidate set.

Computational work has also focused on evaluating candidate topologies more efficiently. Accelerated low-rank updates and parallel computation can process many DC power flows without repeatedly factorizing the network matrix \cite{4-1936}. For contingencies permitting localized de-energization, an iterative heuristic restricts the contingency set and switchable neighborhood to find feasible solutions faster \cite{4-2178}. These gains trade model comprehensiveness or optimality guarantees for speed and therefore require explicit reporting of stopping criteria and feasibility checks. AC-informed parameter optimization provides another compromise by calibrating DC models against AC operating points \cite{4-b1-34}. Together, these methods seek operationally useful solutions within the limited time available for preventive or corrective control.

\subsubsection{AC TTO Problem}
AC TTO combines nonconvex AC power-flow constraints with discrete topology decisions, and DC approximations can produce physically infeasible switching plans. Ref.~\cite{4-2125} replaces binary variables with a circuit-based continuous switch model, converting mixed-integer nonlinear programming into nonlinear programming. This approach improves scalability but still depends on heuristic recovery of discrete actions. Ref. \cite{4-2123} tightens quadratic convex relaxations with valid inequalities, improving relaxation quality of the AC TTO problem. 
Differentiation through AC power-flow solutions provides local sensitivities to admittance and topology changes, although it requires a nonsingular power-flow Jacobian \cite{4-2126}. Such sensitivities can guide candidate selection without repeatedly solving the full problem, but their local nature must be respected near large topology changes. Randomized switching instead optimizes a distribution over configurations rather than selecting only one topology \cite{4-2160}. 
Overall, the above solution methods for AC TTO problems spans continuous reformulations, stronger relaxations, sensitivity-based screening, and randomized search. However, no single approach simultaneously achieves scalability, global optimality, and physical fidelity.

\subsection{AI-Based Solution Methods}
Artificial-intelligence (AI) methods use reinforcement learning (RL), graph neural networks (GNNs), and other learning models to explore combinatorial action spaces. A recent survey identifies state representation, action encoding, reward design, safety constraints, and cross-network generalization as central design issues \cite{4-2007}. Representative studies illustrate different AI-based methods for addressing these considerations. 
Ref.~\cite{4-1371} replaces the evaluation function in sequential heuristics with a gated GNN trained by RL and applies feasibility recovery after learned branch selection.
AlphaZero-based methods combine policy and value networks with online search for congestion management \cite{4-1743}. Hierarchical single- and multi-agent RL reduce per-step search by partitioning states or actions \cite{4-b1-38,4-b1-36}. This hierarchy avoids evaluating the complete action set at every decision point. Graph-enhanced model-free RL masks infeasible actions while balancing operating cost and supply reliability \cite{4-b1-26}. In centrally coordinated multi-agent RL, regional agents propose actions and a coordinating agent selects the final operation \cite{4-b1-33}. This architecture retains local observations while coordinating regions, but multi-operator use would require explicit data-exchange and decision-authority rules.

The Learning to Run a Power Network challenge provides a common simulation environment, task definition, and benchmark for grid operation including TTO \cite{4-1937}. It has enabled comparison of agents over sequential operating conditions rather than isolated snapshots. Learning-assisted optimization can use GNN predictions to shortlist topologies while retaining OPF and confidence checks in the decision loop \cite{4-b1-27}. Heterogeneous representations address busbar information asymmetry and improve transfer to unseen $N-1$ scenarios, although out-of-distribution performance remains limited \cite{4-b1-29}. Soft-label imitation learning can also rank several viable actions before $N-1$ screening \cite{4-b1-28}. These hybrid designs reduce search effort without requiring a learned model to establish feasibility by itself.

Dispatch-aware neural networks and large-language-model-guided safe RL incorporate OPF constraints or safety costs during learning \cite{4-2177,4-2171}. Map-Elites generates diverse candidate topologies for subsequent validation \cite{4-2026-4}. Diversity is useful when operators must compare actions with different costs, switching burdens, and security margins. 
Overall, most AI-based methods still require checks of AC feasibility, $N-1$ security, transient stability, and protection rule. Training data may also omit rare disturbances that dominate operational risk. 

\section{Application Scenarios of TTO}\label{sec-4}
Beyond conventional application scenarios such as generation cost reduction and congestion management, recent studies have extended TTO to emerging scenarios, including extreme-weather risk mitigation, cyber-physical resilience, and system-stability enhancement. 
Regarding implementation for conventional congestion management, a new tool called GridOptions has been developed. It integrates fast DC screening, multi-objective selection, AC contingency analysis, and control-room support for topological remedial actions \cite{4-1934}. 

\subsection{Wildfire Risk Mitigation and Extreme Weather Adaptation}
Wildfires, strong winds and high temperatures increasingly threaten normal grid operation. Utilities use public safety power shutoffs (PSPS) or optimal power shutoffs to de-energize selected facilities when ignition risk is high. This preventive action reduces ignition exposure but may disconnect customers who depend on electricity for communication, cooling, or medical equipment. Unlike conventional economic dispatch, PSPS therefore balances wildfire risk, outage losses, reliability, and social impacts \cite{4-b1-24,4-b1-25}. Security-constrained optimal power shutoffs preserve emergency-response capability after de-energization \cite{4-b1-23}.

Weather conditions, line status and failure probability are not independent. An equity-aware distributionally robust model treats outage distributions as decision-dependent and weights consequences by social vulnerability \cite{4-1942}. Dynamic line-switching models similarly represent how weather risk and failure probability change with line status \cite{4-2170}. These formulations move beyond fixed risk scores by allowing a topology decision to alter subsequent uncertainty. They can support preventive risk reduction, critical-load prioritization, and post-event recovery. Their practical value nevertheless depends on reliable data of weather, asset condition and community impacts.

\subsection{Cybersecurity and Stability Enhancement}
TTO depends on energy management systems, supervisory control and data acquisition networks. Attackers can therefore manipulate state estimates, model parameters, or control commands to influence topology decisions. Ref.~\cite{4-1768} uses TTO to mitigate coordinated cyber-physical attacks and reports reduced load shedding in its case studies. 
Moreover, topology actions can impact dynamic performance rather than steady-state performance alone. Ref.~\cite{4-2004} uses small-signal stability metrics in a graph-based mixed-integer formulation for line-set design. For large disturbances, transient-stability-constrained scheduling combines unit dispatch with transmission switching \cite{4-1757}. These studies broaden stability-oriented topology optimization, but online use still requires accurate dynamic models and protection checks after switching.

\section{Challenges and Future Directions}\label{sec-5}

Despite the substantial advances reviewed above, key barriers to the secure, scalable, and routine deployment of TTO remain. First, the main modeling challenge is balancing physical fidelity with computational tractability. DC approximations can misrepresent losses, reactive power, and voltage limits, whereas detailed AC and dynamic models remain expensive. Future research should combine adaptive multi-fidelity screening with final certification of AC feasibility, dynamic stability, protection coordination, and executable switching sequences. Moreover, scalability is difficult to ensure when $N-1$ contingencies, uncertainty, multiple substations, and intertemporal switching constraints are considered together. Future work should integrate decomposition, parallel computing, warm starts, and bound-preserving learning-assisted search across different time horizons. 

Second, AI-based methods remain difficult to trust outside their training distributions. Unseen network structures, rare disturbances, changing operating policies, and incomplete training data can produce confident but unsafe actions. Future research should prioritize topology-aware representations, out-of-distribution detection, physics-constrained learning, and benchmarks that test transfer across networks and contingencies. AI recommendations should remain subject to deterministic security validation.

Third, operational deployment involves constraints that optimization studies often omit. Switching orders, crew and maintenance conditions, protection settings, operator workload, and software integration can invalidate an otherwise feasible topology. Future TTO tools should be co-designed with operators, support human approval and fallback actions, and progress through digital-twin tests and staged field trials. 

Forth, TTO creates a cyber-physical control surface whose data and commands can be attacked. Corrupted state estimates, topology models, or switching instructions can turn an optimization benefit into a security hazard. Future architectures should combine authentication, provenance,  anomaly detection, and adversarial testing with robust TTO. Cyber and physical contingencies should be evaluated jointly, rather than treating cybersecurity as an external layer. 

Fifth, the market design and regulatory framework for topology control remain underdeveloped. Topology switching can alter locational marginal prices, congestion surpluses, transmission-loss allocations, reserve procurement requirements, and reliability benefits across market participants and balancing areas. However, most existing formulations minimize production cost or congestion cost without explicitly modeling market incentives, benefit allocation, compensation mechanisms, or operational liability. Future work should develop market-compatible TTO objectives, transparent benefit-allocation and cost-recovery mechanisms, and safeguards against strategic or unduly discriminatory switching decisions.

Sixth, inter-area coordination and interoperability are essential when topology actions modify inter-area power transfers and loop flows across control-area boundaries. Transmission system operators may apply different network models, contingency assessment criteria, data-exchange policies, and switching authorities. Thus, a topology action that relieves congestion in one area may increase line loading, reduce security margins, or create reliability concerns in adjacent areas. Future work should develop privacy-preserving distributed optimization, coordinated security-assessment protocols, and inter-TSO coordination mechanisms to support multi-area TTO implementation.

\section{Conclusion}\label{sec-6}

In this paper, we surveyed recent advances in TTO models, solution methods, and application scenarios. TTO has evolved from transmission-line switching to busbar and substation reconfiguration, supported by AC, robust, stochastic, and security-constrained formulations. Mixed-integer optimization remains the main solution paradigm, while learning-based methods are increasingly used to accelerate the solution process. The application scope has expanded beyond conventional scenarios to emerging ones, including wildfire-risk mitigation and cybersecurity enhancement. 
The principal challenge is to translate computational advances into secure and deployable grid-operation practices. Further progress will require scalable AC and dynamic-security-constrained formulations, protection-aware switching, trustworthy AI, market-compatible incentive mechanisms, cybersecurity safeguards, and interoperable multi-operator coordination. With these capabilities in place, TTO can transform transmission topology into a controllable operational resource for more economical, flexible, and resilient power systems.

\bibliographystyle{IEEEtran}
\bibliography{ref}

\end{document}